\documentclass[11pt]{amsart}
\usepackage[T1]{fontenc}
\usepackage{amssymb,amsmath,amsthm}
\usepackage[margin=1.2in]{geometry}

\newtheorem{mainthm}{Theorem}

\newtheorem{theorem}{Theorem}[section]
\newtheorem{lemma}[theorem]{Lemma}
\newtheorem{corollary}[theorem]{Corollary}

\theoremstyle{remark}
\newtheorem{remark}[theorem]{Remark}
\newcommand{\D}{\mathsf{D}}
\newcommand{\s}{\mathsf{s}}
\newcommand{\G}{C_3^3}
\newcommand{\el}[1]{\mathtt{#1}}

\title[Generalized Davenport constants of rank-three groups]{Generalized Davenport constants
of $C_3^3$, $C_{p^a}^3$ and related groups of rank three}
\author{Sze Chun Yiu}
\address{Department of Physics, Stockholm University, SE-106 91 Stockholm, Sweden}
\email{sze-chun.yiu@fysik.su.se}
\date{}
\subjclass[2020]{11B30, 11P70, 20K01}
\keywords{Davenport constant, generalized Davenport constant, zero-sum sequence, cap set, Noether number}

\begin{document}

\begin{abstract}
For a finite abelian group $G$ and $k \ge 1$, let $\D_k(G)$ be the least $\ell$ such that
every sequence over $G$ of length at least $\ell$ has $k$ pairwise disjoint nonempty zero-sum
subsequences. We prove two results. First, $\D_k(\G) = 3k+5$ for every $k \ge 2$; in
particular $\D_3(\G)=14$. The literature records $\D_3(\G)=15$ and $\D_k(\G)=3k+6$ for
$k \ge 3$ under the same definition; we show that the example offered for the lower bound $15$
cannot exist, while the main theorem of the paper containing it, which uses only upper bounds,
is unaffected. The proof of the upper bound is short and self-contained: besides Olson's congruence,
which also gives $\s_{\le 4}(\G) \le 10$, it uses only a statement about caps in $\mathrm{AG}(3,3)$ (a cap
has at most $9$ points, and the points of a $9$-cap through the origin sum to $0$), which we
prove by counting planes. The finite statements involved were also confirmed by exhaustive
computation. Second,
$\D_2(C_n^3) = (9n-5)/2$ whenever $n$ is a power of a prime $p \ge 5$. The lower bound is a
theorem of Freeze and Schmid; the upper bound is the argument used by the author for $n=5$
in an earlier preprint, carried out for general $n$ through a binomial criterion of Zhao, proved here by Olson's group-algebra
method, and an evaluation by Lucas's theorem that is nonzero modulo $p$ exactly when
$p \ne 3$. As a consequence, the lower bound of Freeze and Schmid is a fixed point of the
quotient inequality, and we determine $\D_k(C_n^3)$ for all $k \ge 2$ when $n=3^b$ or
$2\cdot3^b$ with $b \ge 1$, $\D_2(C_n^3)$ for $n=3^bp^a$ and $2\cdot3^bp^a$ with $p \ge 5$
prime, $a \ge 1$ and $b \ge 0$, and $\D_k(C_{n_1}\oplus C_{n_1s}\oplus C_{n_1s})$ for all
$k \ge 2$ and $s \ge 1$, where $n_1 \in \{3^b,2\cdot3^b\}$ with $b \ge 1$, which for $s \ge 2$
exceeds the corresponding lower bound of Freeze and Schmid.
\end{abstract}

\maketitle

\section{Introduction}

Let $G$ be a finite abelian group, written additively. A \emph{sequence} over $G$ is a
finite multiset $S$ of elements of $G$; $|S|$ is its length, $\sigma(S)$ its sum and
$\operatorname{supp}(S)$ the set of elements occurring in it. Subsequences are
sub-multisets, subsequences $A_1,\dots,A_k$ of $S$ are \emph{disjoint} if their product
$A_1\cdots A_k$ is a subsequence of $S$ (they use different positions of $S$), and $S$ is
\emph{zero-sum} if $\sigma(S)=0$. We write $g^m$ for $m$ copies of $g$. For
$G \cong C_{n_1} \oplus \dots \oplus C_{n_r}$ with $n_1 \mid \dots \mid n_r$ let
$\D^*(G)=1+\sum_i (n_i-1)$; this is the quantity called $M(G)$ in \cite{BSP07}. The
Davenport constant $\D(G)$ is the least $\ell$ such that every sequence of length at least
$\ell$ has a nonempty zero-sum subsequence; by Olson \cite{O69}, $\D(G)=\D^*(G)$ for
$p$-groups. For $k \ge 1$ the $k$-th generalized Davenport constant $\D_k(G)$, introduced by
Halter-Koch \cite{HK92}, is the least $\ell$ such that every sequence of length at least
$\ell$ has $k$ pairwise disjoint nonempty zero-sum subsequences; $\D_1 = \D$. For
$\ell \ge 1$ let $\s_{\le \ell}(G)$ be the least $m$ such that every sequence of length at
least $m$ has a nonempty zero-sum subsequence of length at most $\ell$, and
$\eta(G) = \s_{\le \exp(G)}(G)$. See \cite{GG06, GHK06} for background. In
Section~\ref{published} we compare these definitions with those of \cite{BSP07} and
\cite{FS10}; they agree. Item numbers and quotations for \cite{BSP07} and \cite{FS10} refer to
their arXiv versions, as stated in the bibliography.

For groups of rank at most two, $\D_k(G)=\D(G)+(k-1)\exp(G)$ for all $k$
\cite{HK92}, \cite[Remark~5.3]{FS10}. In higher rank the same formula is known when the
exponent is large relative to the group \cite[Remark~5.3]{FS10}, and $\D_k$ is known for
all $k$ for a few further groups; the values of \cite{BSP07} for $\G$ are cited, for instance, in
\cite[Introduction and Section~6]{MOSS15}, and \cite{GS19} treats direct zero-sum
problems in some groups of rank three. For $C_n^3$ the values of $\D_k$ for all $k \ge 2$ that we
know in print are those for $C_2^3$ \cite{DOQ01} (see \cite[Remark~5.3]{FS10}), for $\G$
\cite{BSP07}, which Theorem~\ref{thmA} below corrects, and for $C_5^3$, in the author's
computer-assisted preprint \cite{Y26}. Freeze and Schmid \cite[Theorem~4.1]{FS10} proved a lower
bound which for $C_n^3$ with $n$ odd reads $\D_2(C_n^3) \ge (9n-5)/2$, and for $\G$ gives
$\D_k(\G) \ge 3k+5$ for every $k \ge 2$. For $\G$, Bhowmik and Schlage-Puchta
\cite[Proposition~1]{BSP07} state $\D_2(\G)=11$ and $\D_k(\G)=3k+6$ for $k \ge 3$, and this is
quoted by Freeze and Schmid \cite[Remark~5.3]{FS10} as $\D_0(\G)=6$.

\begin{mainthm}\label{thmA}
$\D_k(\G) = 3k+5$ for every $k \ge 2$. In particular $\D_3(\G)=14$.
\end{mainthm}

\begin{mainthm}\label{thmB}
Let $p \ge 5$ be a prime, $a \ge 1$ and $n=p^a$. Then $\D_2(C_n^3) = (9n-5)/2$.
\end{mainthm}

Freeze and Schmid \cite[Definition~5.2]{FS10} write $\D_0(G)$ for the integer with
$\D_k(G)=\D_0(G)+k\exp(G)$ for all sufficiently large $k$, and $k_{\D}(G)$ for the least $k$ such
that this equality holds for every $k' \ge k$. In this notation Theorem~\ref{thmA} says
$\D_0(\G)=5$ and $k_{\D}(\G)=2$.
For $n=3$ the formula of Theorem~\ref{thmB} gives the known value $\D_2(\G)=11$
\cite{BSP07} (Lemma~\ref{d2} below), although the argument for Theorem~\ref{thmB} does not
apply to $p=3$. For $n=5$ the value $20$ is recorded in the author's preprint
\cite[Proposition~2.4]{Y26} with two
proofs: the argument used here, and the value $\s_{\le 7}(C_5^3)=19$, which is also quoted
in \cite[Lemma~1.7]{Zh25} from a thesis that we have not seen, and which gives
$\D_2(C_5^3) \le \max\{13+7,\,18\}=20$ by \cite[Proposition~3.1]{FS10}. Of the ingredients of
Theorem~\ref{thmB}, the lower bound is \cite[Theorem~4.1]{FS10}, the binomial criterion is
\cite[Lemma~4.4]{Zh25}, which we reprove as Lemma~\ref{window}, and the decomposition into three
zero-sum subsequences is the argument of \cite[Proposition~2.4]{Y26}; the new input is the evaluation of
that criterion by Lucas's theorem (Lemma~\ref{lucas}), which shows that it applies for every $n=p^a$
with $p \ge 5$. For general
$n=p^a$ the upper bounds that we could derive from statements in print are weaker: $5n-4$,
from $\s_{\le 2n-2}(C_n^3)=4n-2$ for $n$ a power of an odd prime \cite[Theorem~1.6]{Z23} and
\cite[Proposition~3.1]{FS10}; and $5n-2$, from \cite[Lemma~3.4 and Remark~3.3]{FS10}. The
published version \cite{ZH26} of \cite{Zh25} (Colloq.\ Math.\ \textbf{181} (2026), 85--115,
doi:10.4064/cm9599-7-2026) proves upper bounds for $\s_{\le k}(G)$ for classes of $p$-groups; its
abstract does not state $\D_2(C_n^3)$. Its full text is available only by subscription and we have
not been able to read it, so we cannot exclude that it contains Theorem~\ref{thmB} or a statement
implying it. The second
arXiv version of \cite{Zh25} (13 December 2026), which carries the title of \cite{ZH26}, states
no result on $\D_k$ with $k \ge 2$. Its Theorems~1.1--1.3, 4.7 and~4.8 give bounds
$\s_{\le \ell}(G) \le 2\D(G)-\ell$; through \cite[Proposition~3.1(3)]{FS10} such a bound gives
$\D_2(C_n^3) \le (9n-5)/2$ only for $(3n-5)/2 \le \ell \le (3n-1)/2$, and for $n=p^a$ with
$p \ge 5$ none of these theorems applies at those $\ell$.

Section~\ref{sec:fixed} combines the two theorems with the quotient inequality
$\D_k(G) \le \D_{\D_k(H)}(G/H)$ \cite[Theorem~3.6]{FS10}, which goes back to \cite{DOQ01}. For the
groups below the lower bound of \cite[Theorem~4.1]{FS10} turns out to be a fixed point of this
inequality, and we obtain, for every $b \ge 1$ and $k \ge 2$,
\[
\D_k(C_{3^b}^3)=3^bk+\tfrac{5(3^b-1)}{2}, \qquad \D_k(C_{2\cdot3^b}^3)=2\cdot3^bk+5\cdot3^b-2
\]
(Theorem~\ref{thmC}(2)); for $p \ge 5$ prime, $a \ge 1$ and $b \ge 0$, $\D_2(C_n^3)=(9n-5)/2$ for
$n=3^bp^a$ and $\D_2(C_n^3)=9n/2-2$ for $n=2\cdot3^bp^a$ (Theorem~\ref{thmC}(3)); and, for
$n_1 \in \{3^b,2\cdot3^b\}$ with $b \ge 1$, $s \ge 1$ and $G=C_{n_1}\oplus C_{n_1s}\oplus C_{n_1s}$,
\[
\D_k(G)=\D^*(G)+(k-1)\exp(G)+\lfloor n_1/2\rfloor
\]
(Theorem~\ref{thmD}), which for $s \ge 2$ exceeds the lower bounds of \cite[Section~4]{FS10}.

The two theorems are proved independently. Sections~\ref{facts-sec}--\ref{comp} concern
$\G$: Section~\ref{facts-sec} lists the known facts used, Section~\ref{proof} proves
Theorem~\ref{thmA}, Section~\ref{published} checks the conventions and describes what the
published argument for the lower bound $15$ contains and why its example cannot exist,
Section~\ref{cons} records consequences and Section~\ref{comp} describes the computations,
by two routes.
Sections~\ref{lowerB} and~\ref{upperB} prove Theorem~\ref{thmB}, and Section~\ref{sec:fixed}
proves the consequences stated above.

\section{Known facts about $\G$}\label{facts-sec}

Elements of $\G$ are written as digit strings such as $\el{012}$. In
Sections~\ref{facts-sec}--\ref{comp} call a nonempty zero-sum subsequence
\emph{short} if its length is at most $3 = \exp(\G)$; zero-sum subsequences are nonempty
unless said otherwise.

\begin{lemma}\label{facts}
\begin{enumerate}
\item $\D(\G)=7$.
\item $\eta(\G)=17$.
\item $\s_{\le 4}(\G)=10$.
\item Let $A \subseteq \G \setminus \{0\}$ be a set with $A \cap (-A) = \emptyset$ and with no
three distinct elements summing to $0$. Then $|A| \le 8$, and if $|A|=8$ then $\sigma(A)=0$.
\end{enumerate}
\end{lemma}

(1) is Olson's theorem for $p$-groups \cite{O69}; it also follows from Lemma~\ref{olson}
below. (2) is stated in \cite{vEBK69}; it also follows from (4),
see below. (3) is \cite[Proposition~4]{BSP07}, whose proof does not use \cite[Lemma~2]{BSP07},
and \cite[Theorem~1.6]{Z23}. Only the upper bound $\s_{\le 4}(\G) \le 10$ is used below; we
give Zhang's short proof of it after the proof of (2). (4) is stated as
Properties~1 and~2 in \cite[Section~3]{vEBK69}, with the proof deferred to a companion
report that we have not seen. In \cite{BSP07} the bound $|A| \le 8$ is Lemma~1(3), which is
derived there from the classification of the $8$-element sets in Lemma~1(2), and $\sigma(A)=0$
is asserted in the proof of Lemma~2 from the same classification; the unique $8$-element set up to
automorphism, $\{x,y,z,x+y,x+y+z,x+2y+z,2x+z,y+2z\}$, is also printed in
\cite[Lemma~12]{BHS09}, and its sum is visibly $0$. We give a self-contained proof of (4).

Geometrically, $A$ satisfies the hypothesis of (4) exactly when $K=A \cup \{0\}$ is a cap
in the affine space $\mathrm{AG}(3,3)$: three distinct points of $\mathbb{F}_3^3$ are
collinear precisely when they sum to $0$, a triple $\{0,x,y\}$ is collinear exactly when
$y=-x$, and $0 \notin A$. So (4) says that a cap has at most $9$ points and that the points
of a $9$-cap through the origin sum to $0$.

\begin{proof}[Proof of (4)]
A plane of $\mathrm{AG}(3,3)$ meets a cap $K$ in at most $4$ points: a cap in
$\mathrm{AG}(2,3)$ meets each of the three lines of a parallel class in at most $2$ points,
so a $5$-point cap would have at most $2$ secants in each of the $4$ parallel classes, at
most $8$ in all, but its $10$ pairs lie on $10$ distinct secants. The $39$ planes form $13$
parallel classes of $3$; a line lies in exactly $4$ planes, and three non-collinear points
lie in exactly one. Counting pairs and triples of points of $K$, with $m=|K|$,
\[
\sum_{\pi} \binom{|\pi\cap K|}{2} = 4\binom{m}{2}, \qquad
\sum_{\pi} \binom{|\pi\cap K|}{3} = \binom{m}{3}.
\]
Since a subset of a cap is a cap, it suffices to exclude $m=10$. If $m=10$, each parallel
class splits $K$ as $\{4,4,2\}$ or $\{4,3,3\}$ and contributes at most $13$ to the first sum,
so $169 \ge 180$, which is false; so $m \le 9$. If $m=9$, the possible splittings are $\{4,4,1\}$, $\{4,3,2\}$ and $\{3,3,3\}$,
contributing $(12,8)$, $(10,5)$ and $(9,3)$ to the two sums. With $u,v,w$ classes of each
type, $u+v+w=13$, $12u+10v+9w=144$ and $8u+5v+3w=84$, whence $u=9$, $v=0$, $w=4$. For a
nonzero linear form $f$ on $\mathbb{F}_3^3$ let $c_j=|K \cap f^{-1}(j)|$; then
$f(\sigma(K)) = c_1+2c_2 \equiv c_1-c_2 \pmod 3$, which vanishes for the splittings
$\{4,4,1\}$ and $\{3,3,3\}$. So $f(\sigma(K))=0$ for every $f$, and $\sigma(A)=\sigma(K)=0$.
\end{proof}

\begin{proof}[Proof of (2)]
A sequence without a short zero-sum subsequence does not contain $0$, has multiplicities at
most $2$, and its support satisfies the hypothesis of (4) (a zero-sum sequence of length at
most $3$ not containing $0$ is a pair $x,-x$, a triple $x,x,x$ or three distinct elements; a triple
$x,x,y$ with $y \ne x$ has sum $y-x \ne 0$). By (4) its length is at most $16$. The support
$B_8$ of the second example in Section~\ref{proof}, taken twice, has length $16$ and no
short zero-sum subsequence.
\end{proof}

\begin{proof}[Proof of the upper bound in (3)]
This is the argument of \cite[Theorem~1.6]{Z23}. Let $S$ be a sequence of length $10$ over
$\G$ with no nonempty zero-sum subsequence of length at most $4$, and let $N_j$ be the number
of sets of $j$ positions of $S$ whose terms sum to $0$. Then $N_j=0$ for $1 \le j \le 4$, and
also for $j \in \{8,9\}$: by (1) a zero-sum subsequence $T$ with $8 \le |T| \le 9$ has a
nonempty proper zero-sum subsequence $U$, and one of $U$ and its complement in $T$ has length
at most $4$. Lemma~\ref{olson} below (with $p=3$ and $\D^*(\G)=7 \le 10$) gives
$1-N_5+N_6-N_7+N_{10} \equiv 0 \pmod 3$. Applying the same lemma to each of the
$\binom{10}{7}=120$ subsequences of length $7$ and summing, a zero-sum set of $j$ positions is
counted $\binom{10-j}{7-j}$ times, that is $10$, $4$ and $1$ times for $j=5,6,7$; so
$120-10N_5+4N_6-N_7 \equiv -N_5+N_6-N_7 \equiv 0 \pmod 3$. Subtracting, $N_{10} \equiv 2
\pmod 3$, which is impossible as $N_{10} \in \{0,1\}$.
\end{proof}

So the upper bound of Theorem~\ref{thmA} rests only on Olson's congruence
(Lemma~\ref{olson}), which gives (1) and the upper bound in (3), and on (4), all proved in
this paper. All four statements were in addition confirmed by computation
(Section~\ref{comp}).

\section{Proof of Theorem \ref{thmA}}\label{proof}

\begin{lemma}\label{d2}
$\D_2(\G) \le 11$.
\end{lemma}
\begin{proof}
Let $|S|=11$. By Lemma~\ref{facts}(3) some ten terms of $S$ contain a zero-sum subsequence
$Z$ with $|Z| \le 4$. The remaining at least $7$ terms contain a zero-sum subsequence by
Lemma~\ref{facts}(1). (This is the argument of \cite[Proposition~5]{BSP07}, and an instance of
\cite[Proposition~3.1(3)]{FS10} with $\ell=4$.)
\end{proof}

\begin{lemma}\label{split}
A zero-sum sequence $T$ over $\G$ with $|T| \ge 12$ has three pairwise disjoint nonempty
zero-sum subsequences.
\end{lemma}
\begin{proof}
Remove one term $a$ from $T$. By Lemma~\ref{d2} the remaining at least $11$ terms contain
disjoint nonempty zero-sum subsequences $U$ and $V$. The rest $R$ of $T$ contains $a$, so it
is nonempty, and $\sigma(R)=\sigma(T)-\sigma(U)-\sigma(V)=0$.
\end{proof}

\begin{lemma}\label{key}
Every zero-sum sequence $T$ over $\G$ with $|T|=15$ has a short zero-sum subsequence.
\end{lemma}
\begin{proof}
Suppose not. Then $0$ does not occur in $T$, no element occurs three times, and
$B=\operatorname{supp}(T)$ satisfies the hypothesis of Lemma~\ref{facts}(4), so $|B| \le 8$.
As multiplicities are at most $2$ and $|T|=15$, we get $|B|=8$, with exactly one element $x$
occurring once. By Lemma~\ref{facts}(4), $\sigma(B)=0$, hence
$\sigma(T)=2\sigma(B)-x=-x \ne 0$, a contradiction.
\end{proof}

Lemma~\ref{key} is known: in the notation of \cite{FGWZZ12}, where $\mathsf{C}_0(G)$ is the
set of integers $t$ with $\D(G)+1 \le t \le \eta(G)-1$ such that every zero-sum sequence of
length $t$ has a short zero-sum subsequence (for $\G$, $8 \le t \le 16$), it is the statement
$15 \in \mathsf{C}_0(\G)$ of \cite[Lemma~29(1)]{FGWZZ12},
proved there by the same argument, with $\sigma(B)=0$ taken from the classification of the
$8$-element sets in \cite[Lemma~1]{BSP07}. The same lemma records $14 \in \mathsf{C}_0(\G)$,
which it attributes to \cite{vEBK69}. What is new here is only its use, through
Lemmas~\ref{d2} and~\ref{split}, for $\D_3(\G)$.

\begin{proof}[Proof of Theorem \ref{thmA}]
\emph{Upper bound.} For $k=2$ this is Lemma~\ref{d2}. Let $|S|=14$ and let
$T=S\cdot g$ with $g=-\sigma(S)$, a zero-sum sequence of length $15$. By Lemma~\ref{key} it
has a short zero-sum subsequence $Z$. The remaining terms form a zero-sum sequence of length
at least $12$, which has three pairwise disjoint zero-sum subsequences by
Lemma~\ref{split}. So $T$ has four pairwise disjoint zero-sum subsequences; at most one of
them contains the appended term $g$, and the other three lie in $S$. Hence
$\D_3(\G) \le 14$. Now let $k \ge 3$ and suppose $\D_k(\G) \le 3k+5$. A sequence of length
$3(k+1)+5 \ge 17$ has a short zero-sum subsequence by Lemma~\ref{facts}(2); removing it
leaves at least $3k+5$ terms, which contain $k$ disjoint zero-sum subsequences.

\emph{Lower bound.} This is \cite[Theorem~4.1]{FS10} with, in the notation there, $(r,s,t)=(3,3,1)$:
$\D_k(\G) \ge \D^*(\G)+3\lfloor 3/2\rfloor+1+3(k-2) = 3k+5$. It is also the case $n_1=n_2=3$ of
Lemma~\ref{lemL} below, which is proved there with a different sequence. The sequence constructed in
\cite{FS10}, with the injection $f$ used there chosen as $f(\{1,2\})=1$, $f(\{1,3\})=2$ and
$f(\{2,3\})=3$, is
\[
\el{110}\ \el{101}\ \el{011}^{2}\ \el{100}^{2}\ \el{010}^{2}\ \el{001}^{\,3k-4}.
\]
A second example for $k=3$ is
$\el{001}\ \el{011}^2\ \el{010}\ \el{112}^2\ \el{111}^2\ \el{100}\ \el{120}^2\ \el{201}^2$,
whose support $B_8$ is an $8$-element set as in Lemma~\ref{facts}(4). It has no short zero-sum
subsequence, and its sum $\el{222}$ is neither $0$ nor one of its terms, so it has no
zero-sum subsequence of length $13$ or $12$; three disjoint zero-sum subsequences would each
have length at least $4$ and their union would be a zero-sum subsequence of length at least
$12$.
\end{proof}

\begin{corollary}\label{long}
Every sequence $S$ over $\G$ with $|S|=14$ and no short zero-sum subsequence has a zero-sum
subsequence of length at least $12$.
\end{corollary}
\begin{proof}
By Theorem~\ref{thmA}, $S$ has three pairwise disjoint zero-sum subsequences. Each has
length at least $4$, and their union is a zero-sum subsequence.
\end{proof}

\begin{remark}\label{direct}
Corollary~\ref{long} can also be proved directly from Lemma~\ref{facts}(4), which shows
how such a subsequence arises. It suffices to find at most two terms of $S$ with sum
$\sigma(S)$, and we may assume that $\sigma(S)$ is neither $0$ nor a term of $S$. With
$B=\operatorname{supp}(S)$, either $|B|=7$ and $S$ consists of every element of $B$ twice, or
$|B|=8$ and exactly two elements $x \ne y$ occur once. In the second case
$\sigma(S)=-(x+y)$, and either $x+y \in B$, when the two copies of $x+y$ have sum
$\sigma(S)$, or $B \cup \{x+y\}$ has nine elements. It does not contain $0$ (else $x,y$ would be a
zero-sum subsequence of length $2$), nor a pair $u,-u$: there is none in $B$, and $x+y=-b$
with $b \in B$ would make $b,x,y$ a zero-sum subsequence of length $3$ (these three are
distinct, since $2x+y \ne 0 \ne x+2y$ for $x \ne y$). So by Lemma~\ref{facts}(4) it contains
three distinct elements with sum $0$; as $B$ contains none, one of them is $x+y$, and the
other two have sum $-(x+y)=\sigma(S)$. In the first case, with $t=\sigma(B)$ and $\sigma(S)=-t$, either
$t \in B$, when the two copies of $t$ have sum $\sigma(S)$, or $B \cup \{t\}$ has eight
elements, does not contain $0$ (as $t=-\sigma(S) \ne 0$) and contains no pair $u,-u$ (as
$-t=\sigma(S)$ is not a term). If it contained no three distinct elements with sum $0$,
Lemma~\ref{facts}(4) would give $\sigma(B)+t=2t=0$, so $t=0$; hence it contains three such
elements, one of them $t$, and the other two have sum $-t=\sigma(S)$. The division into these two shapes and the
computation of the sums go back to \cite[Section~3]{vEBK69}, and the case $|B|=8$ is the
second paragraph of the proof of \cite[Lemma~2]{BSP07}. In fact $\sigma(S) \ne 0$ always: this
is the statement $14 \in \mathsf{C}_0(\G)$, due to van Emde Boas and Kruyswijk (see
\cite[Lemma~29(1)]{FGWZZ12}). Also, $\sigma(S)$ is never a
term of $S$, which was found by the computation of Section~\ref{comp} (control (c5) there); so $S$ has no
zero-sum subsequence of length $13$ or $14$. Neither fact is needed here.
\end{remark}

\begin{remark}\label{equiv}
Given Lemma~\ref{d2}, the bound $\D_3(\G) \le 14$ is equivalent to the finite statement of
Corollary~\ref{long}, called (t3) in Section~\ref{comp}. One direction is
Corollary~\ref{long}. Conversely, let $|S|=14$. If $S$ has a short zero-sum subsequence,
the at least $11$ remaining terms contain two more disjoint ones by Lemma~\ref{d2};
otherwise (t3) gives a zero-sum subsequence of length at least $12$, which splits into three
by Lemma~\ref{split}. Both the proof of Theorem~\ref{thmA} and Remark~\ref{direct} derive
(t3) by hand from Lemma~\ref{facts}; the computations of Section~\ref{comp}, which verify
(t3) directly, are a confirmation and are not used in the proof.
\end{remark}

\section{The published value}\label{published}

The value $\D_3(\G)=15$ is \cite[Proposition~6]{BSP07}. Its upper bound is not in question.
Its lower bound is taken from \cite[Lemma~2]{BSP07}, which asserts that there is a sequence
of $14$ elements, consisting of $7$ distinct elements each taken twice, with no zero-sum
subsequence of length at most $3$ or at least $12$. By Corollary~\ref{long} no sequence of
length $14$ has that property, so the existence statement of that lemma cannot hold. We first
check that the disagreement is not one of convention, and then describe the example.

We read the argument in the arXiv version \texttt{math/0610416v1}, the only arXiv version; we
have not seen the printed chapter (CRM Proc.\ Lecture Notes~43, pp.~307--326), and every
statement in this paper about the content of \cite{BSP07} refers to the arXiv version. The value
$\D_k(\G)=3k+6$ itself is also recorded, with a citation of \cite{BSP07}, in the published papers
\cite[Remark~5.3]{FS10} (as $\D_0(\G)=6$) and \cite[Introduction and Section~6]{MOSS15}. The
following is what the arXiv version contains; we do not claim to know how the slip arose.

\subsection*{The definitions agree}
In \cite[Section~1]{BSP07}: ``Denote by $D_k(G)$ the least integer $n$, such that every multiset
of $n$ elements contains $k$ disjoint zerosum subsets''; the same sentence defines a second
function, ``the least integer $n$, such that every multiset of $n$ elements contains a
zerosum subset consisting of at most $k$ elements'', which is our $\s_{\le k}$ and which
\cite{BSP07} writes $D^k(G)$, with the index raised; the values $17$, $10$ and $9$ listed in
\cite[Proposition~1]{BSP07} under $D^3$, $D^4$ and $D^5$ are its values of $\eta(\G)$,
$\s_{\le 4}(\G)$ and $\s_{\le 5}(\G)$. Proposition~6 of \cite{BSP07} concerns the first function: it is written
$D_3(\mathbb{Z}_3^3)$, with the index lowered, and its upper bound is derived from Propositions~4
and~5 ($D^4=10$ and $D_2=11$), which gives three disjoint zero-sum subsets by removing a zero-sum
subset of at most $4$ elements. Its lower bound is taken from Lemma~2, which is stated in terms of
zero-sum subsets of at most $3$ or at least $12$ elements; it bears on $\D_3(\G)$ through the
equivalence given by Lemma~\ref{split} (see Remark~\ref{equiv}). In
\cite[Definition~2.1]{FS10}, $\D_k(G)$ is ``the smallest integer $\ell \in \mathbb{N}$ such
that every sequence $S \in \mathcal{F}(G)$ of length $|S| \ge \ell$ is divisible by a product of
$k$ non-empty zero-sum sequences''. Both are the definition of Section~1. Disjointness is by
position in both: the extremal multisets described in \cite[Proposition~8]{BSP07} contain
several disjoint copies of $b^3$ for one element $b$, and \cite[Proposition~5]{BSP07} removes
a zero-sum subset and recurses. There is no shift of index: both \cite{BSP07} and
\cite{FS10} have $\D_2(\G)=11$, both have $\D(\G)=7$ (in \cite{BSP07} through $D=M$ for
$p$-groups), and the words of \cite[Proposition~8]{BSP07}, ``multisets of
size $3k+5$ which do not have $k$ disjoint zerosum subsets'', mean $\D_k(\G) \ge 3k+6$ under
the same ``least $n$'' convention. Sequences and multisets are the same objects here. The
quotation in \cite[Remark~5.3]{FS10} reads ``$\D_0(C_3^3)=6$ and $k_{\D}(C_2^3)=3$.
Additionally, $\D_1(C_3^3)=7$ and $\D_2(C_3^3)=11$'' (the second group is evidently meant to be
$C_3^3$; we read the arXiv version), credits the value to \cite{BSP07} and gives no proof. So
the printed $\D_k(\G)=3k+6$ for $k \ge 3$ and Theorem~\ref{thmA} are statements about the
same quantity.

\subsection*{The example of \cite[Lemma~2]{BSP07}}
The figure offered as the example shows six cells with multiplicity two and a further cell
marked $a$, which the text says is not in the sequence. The paper places the origin in the
lower left corner and states that coordinates are read ``in the order of board, row and
column'', so rows are counted from the bottom. Two figures that tell this reading apart from the
reading (board, column, row), again with rows counted from the bottom, agree with the text only in
the second: in the proof of \cite[Proposition~7]{BSP07} the text names the point $(2,0,1)$ and the
figure marks the cell in the left column and middle row of the third board, and in the
introductory example of \cite[Section~1]{BSP07} the element $(0,1,2)$, said to occur at least
twice, is the cell marked $2$ in the middle column and top row of the first board. (We name these two
because they discriminate; we have not compared every figure of \cite{BSP07} with its text. The
figure of Lemma~2 cannot be checked against its own text, as it shows only twelve terms. The introductory example is not
consistent with its text under either reading in two other respects: the cell marked $a$, said to
be $(1,2,1)$, lies elsewhere, and the element $(1,1,1)$, said to be in the multiset, is not
marked.) The two readings differ by swapping the last two
coordinates, which is an automorphism of $\G$, so nothing below depends on the choice. In the
second reading the six points are $\el{001}, \el{010}, \el{100}, \el{212}, \el{201}, \el{221}$
and $a=\el{111}$. That is twelve terms, not fourteen. A seventh doubled point keeps the
sequence free of short zero-sum subsequences only if it is one of
$\el{011}, \el{110}, \el{210}, \el{222}$, and in each case two terms sum to the total
$\sigma$, so a zero-sum subsequence of length $12$ remains:
\[
\begin{array}{c|c|c}
\text{seventh point} & \sigma & \text{two terms with sum } \sigma\\ \hline
\el{011} & \el{210} & \el{001},\ \el{212}\\
\el{110} & \el{111} & \el{001},\ \el{110}\\
\el{210} & \el{011} & \el{001},\ \el{010}\\
\el{222} & \el{002} & \el{001},\ \el{001}
\end{array}
\]
The text says that the sum of all elements equals $(2,2,2)$, that $a$ is the inverse of
this element, and that $a$ is not the sum of two elements, ``either the sum of an element
in the lowest layer with an element of the middle layer, or the sum of two elements in the
upper layer, but both possibilities are easily dismissed''. Only the completion $\el{110}$
matches the stated sum: its seven distinct points sum to $\el{222}$, and the fourteen
terms then sum to $\el{111}=a$. For that completion $a=\el{001}+\el{110}$, where $\el{001}$ lies in
the lowest layer and $\el{110}$ in the middle layer (the layers being the boards, that is,
the first coordinate): this is one of the two possibilities the text dismisses. Deleting
one copy each of $\el{001}$ and $\el{110}$ leaves a zero-sum subsequence of length $12$, and
this sequence has three pairwise disjoint zero-sum subsequences. On this reading the text
tests the right quantity, and only the step ``easily dismissed'' fails. A sign slip does not
explain the discrepancy either: had $-\sigma$ been tested in place of $\sigma$, the test would
pass only for the completions $\el{011}$ and $\el{210}$, for which neither the seven distinct
points nor the fourteen terms sum to $(2,2,2)$. In each of the four completions $a$ is in
fact a sum of two terms ($\el{011}+\el{100}$, $\el{001}+\el{110}$, $\el{201}+\el{210}$,
$\el{222}+\el{222}$ respectively). The claims of this paragraph are finite and can be checked
by hand; they were also checked by the program described at the end of Section~\ref{comp}.

\subsection*{What depends on the example, and what does not}
The entry $\D_k(\G)=3k+6$ ($k \ge 3$) of \cite[Proposition~1]{BSP07} and
\cite[Proposition~8]{BSP07}, which classifies the sequences of length $3k+5$ without $k$
disjoint zero-sum subsequences, rest on the example; by Theorem~\ref{thmA} that family is
empty. The same applies to the remark in the introduction of
\cite{BSP07} that the bound $\D(G) \le M(G)+2$ for $G=C_3 \oplus C_3 \oplus C_{3d}$,
attributed there to \cite{DOQ01}, is the best the quotient method can give, ``since for
every $d \ge 3$ there exists a sequence $A \subseteq G$ with $3d+5$ elements, which does not
contain $d$ pairwise disjoint zerosum subsets''. Read literally, for sequences over $G$, this existence statement is
true, since for $g \in G$ of order $3d$ the sequence $g^{3d+5}$ does not even contain two disjoint
zero-sum subsequences; we do not dispute it in that reading. We read it for sequences over $\G$,
which is what the quotient method uses; in that reading there is no
such sequence by Theorem~\ref{thmA}, and the method gives $M(G)+1$ (Corollary~\ref{quot}). The attribution of $M(G)+2$ to \cite{DOQ01}
in \cite{BSP07} is accurate: \cite[Lemma~3.12, p.~126]{DOQ01} reads ``$D_1(Z_3^3)=7$ and
$D_n(Z_3^3)\le 3n+6$ for $n\ge 2$'' (derived from $\D_2(\G)\le 12$ and $\D_3(\G)\le 15$ by
their Corollary~2.5), and \cite[Proposition~4.2, p.~127]{DOQ01} reads ``If
$G=C_3\otimes C_{3n}\otimes C_{3nm}$, then $D(G)\le M(G)+2$'', which is $3d+6$ for
$G=C_3\oplus C_3\oplus C_{3d}$. The later paper of Bhowmik, Halupczok and Schlage-Puchta says
instead ``Delorme, Ordaz and Quiroz showed that $\D(G) \le 3n+5$, which is $1$ more than the
exact value'' \cite[Introduction]{BHS09}; this does not match \cite{DOQ01}, although $3n+5$ is
the bound that Corollary~\ref{quot} gives for these groups. Delorme, Ordaz and Quiroz \cite{DOQ01} give upper bounds for $\D_n(\G)$ only, with no
lower bound and no claim that $3n+6$ is attained; the value $3k+6$ originates in
\cite[Propositions~1 and~8]{BSP07}, and the upper bound of Theorem~\ref{thmA} is not in
\cite{DOQ01}.

A later preprint of the same authors \cite[Section~4.1]{BSP17} quotes \cite[Proposition~1]{BSP07}
only for the upper bound $\D_3(\G) \le 15$, which Theorem~\ref{thmA} improves, so it is not affected
either.

The main theorem of \cite{BSP07} (its Theorem~1), $\D(C_3 \oplus C_3 \oplus C_{3d}) = 3d+4$, whose proof
there treats $d$ coprime to $6$ and states that the other cases are already known, without a
reference, does not depend on
Lemma~2, on the lower bound of Proposition~6 or on Proposition~8: about $\G$ its proof uses
only Theorem~2 of \cite{BSP07} (whose proof uses $\D(\G)=7$ and Lemma~1(3), and no $\D_k$ with
$k\ge2$) and Lemma~1(3), both of which remain valid; Lemma~1(3), that $9$ distinct elements of $\G$ contain
a zero-sum subset of at most $3$ elements, also follows from Lemma~\ref{facts}(4). The later paper \cite[Section~5]{BHS09}
lists $15$ multisets of $13$ elements, up to automorphism, with no short zero-sum
subsequence and no three disjoint zero-sum subsequences, which for such multisets is
equivalent, by Lemma~\ref{split}, to having no zero-sum subsequence of length at least $12$.
This is consistent with either value. Our $123552$ such multisets (Section~\ref{comp}) form
exactly $15$ orbits under $\mathrm{GL}(3,3)$ ($8$ of size $5616$ and $7$ of size $11232$), by
the separately written programs described there, in agreement with that list.

\section{Consequences}\label{cons}

\begin{corollary}
$\D_0(\G)=5$ and $k_{\D}(\G)=2$, and the lower bound of \cite[Theorem~4.1]{FS10} is attained
by $\G$ for every $k \ge 2$.
\end{corollary}

For $C_2^3$ the same bound is attained from $k=2$ onward (\cite[Remark~5.3]{FS10}, where it
is attributed to \cite{DOQ01}), and a computer-assisted preprint of the author \cite{Y26} reports the
same for $C_5^3$; its introduction repeats $\D_k(\G)=3k+6$ from \cite{BSP07} and states
that the bound is attained exactly when $p \ne 3$, which Theorem~\ref{thmA} corrects. So for $p \in \{2,3,5\}$ the bound is attained by $C_p^3$ from $k=2$
onward, the case $p=5$ resting on that preprint; we know of no prime for which it fails.
For $k=2$ alone, Theorem~\ref{thmB} shows that the bound is attained by $C_{p^a}^3$ for every
prime $p \ge 5$ and every $a \ge 1$.

\begin{remark}[Noether numbers]\label{noether}
Let $F$ be an algebraically closed field and $G$ a finite group with $\mathrm{char}(F) \nmid |G|$,
and let $\beta_k(G)$ be the $k$-th generalized Noether number of Cziszter and Domokos. For
abelian $G$ one has $\beta_k(G)=\D_k(G)$ for all $k \ge 1$ \cite[Proposition~4.7.4]{CDG16}. So,
for $\mathrm{char}(F) \ne 3$, Theorem~\ref{thmA} gives $\beta_k(\G)=3k+5$ for every $k \ge 2$, where for $k \ge 3$
\cite{BSP07} implies $3k+6$; and, for
$\mathrm{char}(F) \ne p$, Theorem~\ref{thmB} gives $\beta_2(C_{p^a}^3)=(9p^a-5)/2$ for primes
$p \ge 5$. Through the inequality $\beta_k(G) \le \beta_{kl}(H)$ for a subgroup $H$ of index $l$
\cite[Section~5.1, (9)(a)]{CDG16} (valid when $\mathrm{char}(F) \nmid |G|$), taken at
$k=1$, every group with a subgroup isomorphic to $\G$ of index $3$ satisfies
$\beta(G) \le \beta_3(\G) = 14$ when $\mathrm{char}(F) \ne 3$. We have not
found $\beta_k(\G)$ stated explicitly in print.
\end{remark}

\begin{corollary}\label{quot}
Let $a \mid b$ and $G = C_3 \oplus C_{3a} \oplus C_{3b}$. Then
$\D(G) \le 3a+3b+2 = \D^*(G)+1$. More generally, for every finite abelian group $G$ with a
subgroup $H$ such that $G/H \cong \G$, and every $k \ge 1$,
$\D_k(G) \le 3\,\D_k(H)+5$. In particular $\D(C_{3n}^3) \le 3\,\D(C_n^3)+5$, and
$\D(C_{15}^3) \le 44$.
\end{corollary}
\begin{proof}
By \cite[Theorem~3.6]{FS10}, where the inequality is attributed to \cite{DOQ01},
$\D_k(G) \le \D_{m}(G/H)$ with $m=\D_k(H)$. If $m \ge 2$, Theorem~\ref{thmA} gives
$\D_m(\G)=3m+5$; if $m=1$ then $\D_1(\G)=7 \le 8$. For $G=C_3 \oplus C_{3a} \oplus C_{3b}$
take $H=3G \cong C_a \oplus C_b$, with $\D(H)=a+b-1$ \cite{O69b} and $\D^*(G)=3a+3b+1$. For $C_{3n}^3$
take $H=3G \cong C_n^3$, and $\D(C_5^3)=13$ \cite{O69}.
\end{proof}

For $a=1$ the corollary is weaker than the equality $\D(G)=\D^*(G)$
(\cite{BSP07} for $b$ coprime to $6$; for the other $b$ it is stated there to be already known, without
a reference). When $a$ and $b$
are powers of $3$, $G$ is a $3$-group and $\D(G)=\D^*(G)$ by \cite{O69}. Equality is also known
in further cases, for instance by \cite[Corollary~1.5]{vEBK69}. For the other groups with
$a \ge 2$, and for $C_{15}^3$, the previously recorded value $\D_k(\G)=3k+6$ would
give $\D^*(G)+2$ and $45$ by the same method; we have not found a better bound in print for
them (\cite[Proposition~4.2]{DOQ01} gives $\D^*(G)+2$), but our search was not exhaustive. The lower bound $\D(C_{15}^3) \ge \D^*(C_{15}^3)=43$ is classical.

\section{Computational confirmation}\label{comp}

No step of the proofs in this paper uses a computation. The finite statements about $\G$ used
in Sections~\ref{facts-sec}--\ref{published} were in addition verified by exhaustive
computation, along two routes with separately written programs. Each route was also run on
control instances whose answers are known; they are listed, with their outputs, in the ancillary
files.

\emph{Census route.} An enumeration of multisets, which discards a partial multiset as soon as
its last element completes a zero-sum subsequence of at most the relevant length, confirms the
following. The program is the census module of the open-source instrument Hypersearch (MIT
licence), a single Python file using only the standard library; its source is included in the
ancillary files.
\begin{enumerate}
\item[(t1)] no multiset of $10$ elements avoids zero-sum subsequences of length at most $4$
      (there are $20124$ of $9$ elements that do);
\item[(t2)] no multiset of $7$ elements is zero-sum free (there are $69264$ of $6$ elements);
\item[(t3)] no multiset of $14$ elements avoids zero-sum subsequences of length at most $3$ and of
      length at least $12$ (there are $38376$ of $14$ elements avoiding the short ones, and
      $123552$ of $13$ elements avoiding both kinds);
\item[(t4)] no multiset of $17$ elements avoids zero-sum subsequences of length at most $3$ (there
      are $702$ of $16$ elements that do).
\end{enumerate}
(t1), (t2) and (t4) are Lemma~\ref{facts}(3), (1) and (2); (t3) is Corollary~\ref{long}. The
counts in (t1)--(t4) are also printed by the third verification described below.

\emph{Packing route.} Two separately written programs count, for given $n$ and $k$, the
multisets of $n$ elements without a zero-sum subsequence of length at most $3$ that have
fewer than $k$ pairwise disjoint nonempty zero-sum subsequences. They confirm that there is
no such multiset of $17$ elements and that every one of $7$, $11$, $14$ and $16$ elements has
at least $1$, $2$, $3$ and $4$ disjoint zero-sum subsequences respectively; since removing a
short zero-sum subsequence leaves at least $|S|-3$ terms, this gives $\D(\G) \le 7$,
$\D_2(\G) \le 11$ and $\D_3(\G) \le 14$ directly. A further, separately written verification
determined $\D_2(\G)=11$ and $\D_3(\G)=14$ by enumerating all multisets without two,
respectively three, disjoint zero-sum subsequences: there are $400608$ of $10$ elements and
none of $11$, and $7336368$ of $13$ elements (in $699$ orbits under $\mathrm{GL}(3,3)$) and
none of $14$. The $123552$ multisets of (t3) form $15$ orbits under $\mathrm{GL}(3,3)$, $8$ of
size $5616$ and $7$ of size $11232$, in agreement with \cite[Section~5]{BHS09}.

Among the control instances, (c5) counts the multisets of $14$ elements without zero-sum
subsequences of length at most $3$ and without zero-sum subsequences of length at least $13$: there
are $38376$, as many as without the short ones alone. So every multiset $S$ of $14$ elements without short
zero-sum subsequences has no zero-sum subsequence of length $13$ or $14$, that is, $\sigma(S)$ is
neither $0$ nor a term of $S$; this is the computation quoted in Remark~\ref{direct}. A further
short program checks the claims of Section~\ref{published} about the example of
\cite[Lemma~2]{BSP07}: it enumerates the $18720$ sets $C$ of $7$ elements for which the sequence
consisting of every element of $C$ twice has no short zero-sum subsequence, finds that each such
sequence has a zero-sum subsequence of length at least $12$, and recomputes the table of
Section~\ref{published} for the six points of the figure.

The source code of all these programs, their inputs and their recorded outputs are provided as
ancillary files with the arXiv version of this paper, with instructions for running them.

\section{The lower bound for $C_n^3$}\label{lowerB}

We include the short proof of the instance of \cite[Theorem~4.1]{FS10} that is needed.

\begin{lemma}\label{lower}
For every odd $n \ge 3$, $\D_2(C_n^3) \ge (9n-5)/2$.
\end{lemma}
\begin{proof}
Let $e_1,e_2,e_3$ be a basis, $g_1=e_1+e_2$, $g_2=e_1+e_3$, $g_3=e_2+e_3$, $h=(n-1)/2$ and
\[
S = e_1^{\,n-1}\, e_2^{\,n-1}\, e_3^{\,n-1}\, g_1^{\,h}\, g_2^{\,h}\, g_3^{\,h+1},
\qquad |S| = \tfrac{9n-7}{2}.
\]
For a subsequence $A$ let $c_i(A)$ be the number of terms of $A$ whose $i$-th coordinate is
nonzero. Every such term has $i$-th coordinate $1$, so $n \mid c_i(A)$ if $A$ is zero-sum.
A nonempty zero-sum subsequence contains some $g_j$, because a subsequence of
$e_1^{n-1}e_2^{n-1}e_3^{n-1}$ with all $c_i$ divisible by $n$ is empty. Any two of
$g_1,g_2,g_3$, equal or not, have a common coordinate in which both are $1$. So two disjoint
nonempty zero-sum subsequences $A,A'$ would give an $i$ with $c_i(A) \ge n$ and
$c_i(A') \ge n$, hence $c_i(S) \ge 2n$. But $c_1(S)=2n-2$ and $c_2(S)=c_3(S)=2n-1$.
\end{proof}

\section{The upper bound for $C_{p^a}^3$}\label{upperB}

Throughout this section $G$ is a finite abelian $p$-group, and $h$ denotes a bound on the length
of zero-sum subsequences, not the index of $\D_k$. For a
sequence $T=g_1\cdots g_L$ and $j \ge 0$ let $N_j(T)$ be the number of sets
$I \subseteq [1,L]$ with $|I|=j$ and $\sum_{i \in I} g_i = 0$; so $N_0(T)=1$. Binomial
coefficients $\binom{x}{y}=x(x-1)\cdots(x-y+1)/y!$ are used for all integers $x$ and
$y \ge 0$, and $\binom{x}{y}=0$ for $y<0$.

\begin{lemma}[Olson]\label{olson}
If $L \ge \D^*(G)$ then $\sum_{j=0}^{L} (-1)^j N_j(T) \equiv 0 \pmod p$.
\end{lemma}
\begin{proof}
Write $G=C_{q_1}\oplus\dots\oplus C_{q_r}$ with basis $e_1,\dots,e_r$ and $q_i$ powers of $p$.
In the group algebra $\mathbb{F}_p[G]$ put $y_i=x^{e_i}-1$; then $y_i^{q_i}=x^{q_ie_i}-1=0$.
For $g=\sum m_ie_i$ we have $x^g=\prod(1+y_i)^{m_i}$, so $1-x^g$ lies in the ideal generated
by $y_1,\dots,y_r$. A product of $L \ge 1+\sum(q_i-1)$ such elements is a combination of
monomials in the $y_i$ of degree at least $L$, each containing some $y_i^{q_i}$, so it is
$0$. Expanding $\prod_{i=1}^{L}(1-x^{g_i})=\sum_I (-1)^{|I|}x^{\sum_{i\in I} g_i}$ and reading
off the coefficient of $x^0$ gives the claim.
\end{proof}

If a sequence $T$ of length $L=\D^*(G)$ had no nonempty zero-sum subsequence, the sum in
Lemma~\ref{olson} would be $N_0(T)=1$; so $\D(G) \le \D^*(G)$, and as $\D(G) \ge \D^*(G)$ always,
$\D(G)=\D^*(G)$ (Olson's theorem \cite{O69}). We write $D=\D(G)=\D^*(G)$.

\begin{lemma}\label{window}
Let $h \ge 1$ be an integer, let $T$ be a zero-sum sequence over $G$ of length $L \ge 2h$,
and let $1 \le i \le 2h-D$.
If $T$ has no nonempty zero-sum subsequence of length at most $h-1$, then
\[
a_i := \binom{L-h}{h-i} + (-1)^i \binom{L-h+i-1}{h-1} \equiv 0 \pmod p .
\]
\end{lemma}
\begin{proof}
Let $0 \le t \le L-D$. Applying Lemma~\ref{olson} to each subsequence of $T$ of length $L-t$
and adding, a zero-sum index set of size $j$ is counted $\binom{L-j}{t}$ times, so
\begin{equation}\label{Et}
\sum_{j=0}^{L} (-1)^j \binom{L-j}{t} N_j(T) \equiv 0 \pmod p .
\end{equation}
Put $u=L-2h+i$, so $1 \le u \le L-D$. Multiply \eqref{Et} by the integer $\binom{-h}{u-t}$
and add over $t=0,\dots,u$. By the Chu--Vandermonde identity
$\sum_t \binom{L-j}{t}\binom{-h}{u-t}=\binom{L-j-h}{u}$, so
\[
\sum_{j=0}^{L} (-1)^j \binom{L-j-h}{u} N_j(T) \equiv 0 \pmod p .
\]
By hypothesis $N_j(T)=0$ for $1 \le j \le h-1$, and since $T$ is zero-sum, complements of
zero-sum subsequences are zero-sum, so $N_j(T)=0$ for $L-h+1 \le j \le L-1$ as well. For
$h \le j \le L-h$ we have $0 \le L-j-h \le L-2h < u$, so $\binom{L-j-h}{u}=0$. Only $j=0$ and
$j=L$ remain, with $N_0(T)=N_L(T)=1$:
$\binom{L-h}{u}+(-1)^L\binom{-h}{u} \equiv 0$. Finally $\binom{L-h}{u}=\binom{L-h}{h-i}$,
and $\binom{-h}{u}=(-1)^u\binom{h+u-1}{u}=(-1)^u\binom{L-h+i-1}{h-1}$ with
$(-1)^{L+u}=(-1)^i$.
\end{proof}

Lemma~\ref{window} is the contrapositive of \cite[Lemma~4.4]{Zh25}, which carries the
additional hypothesis $2h \ge D+2$ (in our notation); this is immaterial, since $a_1=0$ identically and the
case $i=1$ is empty. We have given a proof because we read that paper only in its first
arXiv version.

\begin{lemma}\label{lucas}
Let $p \ge 3$ be a prime, $a \ge 1$, $n=p^a$, $L=(9n-3)/2$ and $h=(3n+1)/2$. Then, for $G=C_n^3$,
$i=2$ is admissible in Lemma~\ref{window}, and
$a_2 \equiv 3\,(-1)^{a(p-1)/2} \pmod p$. In particular $a_2 \not\equiv 0 \pmod p$ exactly when $p \ne 3$.
\end{lemma}
\begin{proof}
Here $D=3n-2$, $2h=3n+1 \le L$ and $2h-D=3$. With $m=(3n-1)/2$ we get $L-h=2m-1$ and
\[
a_2=\binom{2m-1}{m-1}+\binom{2m}{m}=3\binom{2m-1}{m-1}=\tfrac32\binom{2m}{m}.
\]
So $a_2 \equiv 0$ for $p=3$. Let $p \ge 5$ and $r=(p-1)/2$. In base $p$ the number
$m=p^a+(p^a-1)/2$ has the digits $1,r,\dots,r$ and $2m=3p^a-1$ has the digits
$2,p-1,\dots,p-1$. By Lucas's theorem and $\binom{p-1}{r} \equiv (-1)^r$,
$\binom{2m}{m} \equiv \binom{2}{1}\binom{p-1}{r}^a \equiv 2\,(-1)^{ra} \pmod p$.
\end{proof}

\begin{proof}[Proof of Theorem \ref{thmB}]
The lower bound is Lemma~\ref{lower}. For the upper bound it suffices to treat sequences
of length exactly $(9n-5)/2$. Let $S$ be such a sequence over $G=C_n^3$, let $g=-\sigma(S)$ and $T=S\cdot g$, a zero-sum sequence of length
$L=(9n-3)/2$. As $G$ is a $p$-group with $D=\D(G)=\D^*(G)=3n-2$, Lemma~\ref{window} applies with
$h=(3n+1)/2$ and $i=2$, which is admissible by Lemma~\ref{lucas}; so $T$ has a nonempty zero-sum
subsequence $U$ with $|U| \le (3n-1)/2$. The remaining terms form a zero-sum sequence of
length at least $3n-1=D+1$. Remove one of them; the remaining at least $D$ terms contain a
nonempty zero-sum subsequence $V$, and what is left, $W$, is zero-sum and nonempty, as it
contains the removed term. So $T$ is the union of the disjoint nonempty zero-sum
subsequences $U$, $V$, $W$. At most one of them contains the appended term $g$; the other
two lie in $S$.
\end{proof}

\begin{remark}
The proof does not show that every sequence of length $(9n-5)/2$ over $C_n^3$ has a
zero-sum subsequence of length at most $(3n-1)/2$: the subsequence $U$ may contain the
appended term. That statement would follow from \cite[Conjecture~6.2]{Zh25} (in the notation there, the
case $k=(3n-3)/2$), which predicts the stronger bound
$\s_{\le (3n-1)/2}(C_n^3) \le (9n-7)/2$. It is known for $n=3$ and $n=5$
\cite[Lemma~1.7]{Zh25} and, as far as we know, open for $n \ge 7$.
\end{remark}

\begin{remark}
For $L=(9n-3)/2$ and $h=(3n+1)/2$ one has $a_1=0$ and $a_3=-a_2=-3\binom{2m-1}{m-1}$ for
every odd $n$, so for $p=3$ all three vanish modulo $3$ and Lemma~\ref{window} gives nothing
at this length.
The lower bound of Lemma~\ref{lower} holds for $n=3^a$, and it is the exact value for every
$a \ge 1$: for $a=1$ by Theorem~\ref{thmA}, and in general by Theorem~\ref{thmC}(2), which
rests on Theorem~\ref{thmA}.
\end{remark}

\section{Consequences for $C_n^3$ and $C_{n_1}\oplus C_{n_1s}\oplus C_{n_1s}$}\label{sec:fixed}

With Theorems~\ref{thmA} and~\ref{thmB} the lower bound of \cite[Theorem~4.1]{FS10} becomes a
fixed point of the quotient inequality, and this determines $\D_k$ for further groups. For $n \ge 2$
put $\delta(n)=1$ if $n$ is odd and $\delta(n)=0$ if $n$ is even, and
\[
c(n) = n-2+3\lfloor n/2 \rfloor + \delta(n), \qquad F_k(n) = kn + c(n),
\]
so that $c(n)=5(n-1)/2$ for odd $n$, $c(n)=5n/2-2$ for even $n$, $F_k(2)=2k+3$ and $F_k(3)=3k+5$.
For every $n \ge 2$, $F_k(n)$ is the bound of \cite[Theorem~4.1]{FS10} for $C_n^3$ (for odd $n$,
Lemma~\ref{lower} is its case $k=2$). Let $\mathcal N$ be the set of $n \ge 2$ with $\D_j(C_n^3)=F_j(n)$ for every
$j \ge 2$. Theorem~\ref{thmA} says $3 \in \mathcal N$.

\begin{lemma}\label{lemL}
Let $2 \le n_1 \mid n_2$, $G=C_{n_1}\oplus C_{n_2}\oplus C_{n_2}$ and $k \ge 2$. Then
\[
\D_k(G) \ge \D^*(G)+(k-1)n_2+\lfloor n_1/2 \rfloor = (k+1)n_2+n_1-2+\lfloor n_1/2 \rfloor .
\]
\end{lemma}
\begin{proof}
Let $e_1,e_2,e_3$ be a basis with $\mathrm{ord}(e_1)=n_1$ and $\mathrm{ord}(e_2)=\mathrm{ord}(e_3)=n_2$,
put $g_1=e_1+e_2$, $g_2=e_1+e_3$, $g_3=e_2+e_3$, $\delta=\delta(n_1)$, and
\[
S = e_1^{\,n_1-1}\, e_2^{\,n_2-1-\delta}\, e_3^{\,(k-1)n_2-1}\, g_1^{\,\lceil n_1/2\rceil}\,
g_2^{\,\lfloor n_1/2\rfloor}\, g_3^{\,n_2-\lfloor n_1/2\rfloor}.
\]
Then $|S|=(k+1)n_2+n_1+\lfloor n_1/2\rfloor-3$. With $c_i(A)$ as in the proof of
Lemma~\ref{lower}, a subsequence $A$ is zero-sum if and only if $n_1 \mid c_1(A)$, $n_2 \mid c_2(A)$
and $n_2 \mid c_3(A)$, and $c_1(S)=2n_1-1$, $c_2(S)=2n_2-1$, $c_3(S)=kn_2-1$. Suppose
$A_1,\dots,A_k$ are disjoint nonempty zero-sum subsequences. As $\sum_j c_3(A_j) \le kn_2-1$, some
$A=A_j$ has $c_3(A)=0$, so $A$ consists of terms $e_1$, $e_2$, $g_1$; it contains $g_1$, since
otherwise $c_1(A) \le n_1-1$ and $c_2(A) \le n_2-1$ force $A$ to be empty. Hence $c_1(A) \ge n_1$
and $c_2(A) \ge n_2$, and every other $A_{j'}$ has $c_1(A_{j'}) \le n_1-1$ and
$c_2(A_{j'}) \le n_2-1$, hence $c_1(A_{j'})=c_2(A_{j'})=0$, so it consists of at least $n_2$ copies of $e_3$. The $k-1$ of them need
$(k-1)n_2$ copies, but $S$ has $(k-1)n_2-1$.
\end{proof}

For $n_1=n_2=n$ the bound is $F_k(n)$, for every $n \ge 2$, so there Lemma~\ref{lemL} is no
stronger than \cite[Theorem~4.1]{FS10}. Lemma~\ref{lemL} gives the bound of
\cite[Theorem~4.1]{FS10} ($n_1=n_2$) and of \cite[Theorem~3.4]{GS19} ($n_1=2$) by a different
sequence. For $n_1<n_2$ it
exceeds by $\lfloor n_1/2\rfloor$ the lower bounds of \cite[Section~4]{FS10}, which give at most
$\D^*(G)+(k-1)n_2$ for these groups.

We use two inequalities of Freeze and Schmid: $\D_{k+1}(G) \le \max\{\D_k(G)+\exp(G),\,\eta(G)-1\}$,
the case $\ell=\exp(G)$ of \cite[Proposition~3.1(3)]{FS10}, and $\D_k(G) \le \D_{\D_k(H)}(G/H)$ for a subgroup $H$
\cite[Theorem~3.6]{FS10}, attributed there to \cite{DOQ01}; the latter was used in
Corollary~\ref{quot}. The second gives:

\begin{lemma}\label{transfer}
Let $m \in \mathcal N$, let $H$ be a subgroup of $G$ with $G/H \cong C_m^3$, and let $k \ge 1$ with
$\D_k(H) \ge 2$. Then $\D_k(G) \le m\,\D_k(H)+c(m)$.
\end{lemma}
\begin{proof}
By \cite[Theorem~3.6]{FS10}, $\D_k(G) \le \D_j(C_m^3)$ with $j=\D_k(H) \ge 2$, and
$\D_j(C_m^3)=F_j(m)=jm+c(m)$ as $m \in \mathcal N$.
\end{proof}

Corollary~\ref{quot} is the case $m=3$.

\begin{lemma}\label{fixedpoint}
Let $m,q \ge 2$. If $q$ is odd, then $m\,F_k(q)+c(m)=F_k(mq)$; if $q$ is even, then
$m\,F_k(q)+c(m)=F_k(mq)+\lfloor m/2\rfloor$.
\end{lemma}
\begin{proof}
For odd $q$, $m\,F_k(q)+c(m)=kmq+5m(q-1)/2+c(m)$, which is $kmq+(5mq-5)/2=F_k(mq)$ if $m$ is odd
and $kmq+5mq/2-2=F_k(mq)$ if $m$ is even. For even $q$, $m\,F_k(q)+c(m)-F_k(mq)=m(5q/2-2)+c(m)
-(5mq/2-2)=c(m)-2m+2=\lfloor m/2\rfloor$.
\end{proof}

\begin{lemma}\label{two}
$2 \in \mathcal N$, that is, $\D_k(C_2^3)=2k+3$ for every $k \ge 2$.
\end{lemma}
This is known (\cite[Lemma~3.7]{DOQ01}, see \cite{GS19}); we include the short proof.
\begin{proof}
The lower bound is Lemma~\ref{lemL}. Let $|S|=7$. If $0$ is a term or a term is repeated, a
zero-sum subsequence of length at most $2$ leaves at least $5 \ge \D(C_2^3)=4$ terms, which
contain a second one; otherwise $S$ consists of the seven nonzero elements, and $\{e_1,e_2,e_1+e_2\}$
and $\{e_3,e_1+e_3,e_2+e_3,e_1+e_2+e_3\}$ are disjoint zero-sum subsets. So $\D_2(C_2^3) \le 7$.
Eight terms contain $0$ or a repeated term, so $\eta(C_2^3) \le 8$, and
\cite[Proposition~3.1(3)]{FS10} gives $\D_{k+1} \le \max\{\D_k+2,\,7\}=\D_k+2$ for $k \ge 2$.
\end{proof}

\begin{theorem}\label{thmC}
\begin{enumerate}
\item If $m \in \mathcal N$, $q \ge 3$ is odd, $k \ge 2$ and $\D_k(C_q^3)=F_k(q)$, then
      $\D_k(C_{mq}^3)=F_k(mq)$.
\item $3^b \in \mathcal N$ and $2\cdot3^b \in \mathcal N$ for every $b \ge 1$; that is, for all
      $k \ge 2$,
      \[
      \D_k(C_{3^b}^3)=3^bk+\tfrac{5(3^b-1)}{2}, \qquad \D_k(C_{2\cdot3^b}^3)=2\cdot3^bk+5\cdot3^b-2,
      \]
      for example $\D_k(C_9^3)=9k+20$ and $\D_k(C_6^3)=6k+13$. This uses Theorem~\ref{thmA}.
\item $\D_2(C_n^3)=F_2(n)$ for $n=3^bp^a$ and $n=2\cdot3^bp^a$ with $p \ge 5$ prime, $a \ge 1$,
      $b \ge 0$; here $F_2(n)=(9n-5)/2$ for odd $n$ and $9n/2-2$ for even $n$. This uses
      Theorem~\ref{thmB}, and Theorem~\ref{thmA} when $b \ge 1$.
\item For $n \in \{3^b, 2\cdot3^b\}$, $b \ge 1$, one has $\D_0(C_n^3)=c(n)$ and $k_{\D}(C_n^3)=2$ in
      the notation of \cite[Definition~5.2]{FS10}.
\end{enumerate}
\end{theorem}
\begin{proof}
(1) Take $G=C_{mq}^3$ and $H=mG \cong C_q^3$, so $G/H \cong C_m^3$ and $\D_k(H)=F_k(q) \ge 2$.
Lemmas~\ref{transfer} and~\ref{fixedpoint} give $\D_k(G) \le F_k(mq)$, and Lemma~\ref{lemL} with
$n_1=n_2=mq$ gives the reverse inequality.
(2) $3 \in \mathcal N$ is Theorem~\ref{thmA}; apply (1) with $m=3$, $q=3^b$ and induct on $b$; then
apply (1) with $m=2$ (Lemma~\ref{two}) and $q=3^b$.
(3) The proof of (1) at a fixed $k$ uses $\D_k(C_q^3)=F_k(q)$ only at that $k$. For $b \ge 1$ apply
(1) at $k=2$ with $q=p^a$, using Theorem~\ref{thmB}, and $m \in \{3^b,2\cdot3^b\}$, which lies in
$\mathcal N$ by (2). For $b=0$ the case $n=p^a$ is Theorem~\ref{thmB}, and $n=2p^a$ follows from (1)
with $m=2$ and $q=p^a$, without Theorem~\ref{thmA}.
(4) By (2), $\D_k(C_n^3)=c(n)+kn$ for every $k \ge 2$, so $\D_0=c(n)$ and $k_{\D} \le 2$, with
equality unless $\D(C_n^3)=c(n)+n$. For $n=3^b$, $\D(C_n^3)=3n-2<(7n-5)/2$ \cite{O69}. For
$n=2\cdot3^b$, \cite[Theorem~3.6]{FS10} with $H=2G \cong C_{3^b}^3$ and Lemma~\ref{two} give
$\D(C_n^3) \le \D_{3^{b+1}-2}(C_2^3)=3n-1<7n/2-2$. Part (4) uses Theorem~\ref{thmA}, through (2).
\end{proof}

\begin{theorem}\label{thmD}
Let $n_1 \in \mathcal N$, $s \ge 1$ and $k \ge 2$, and let $G=C_{n_1}\oplus C_{n_1s}\oplus C_{n_1s}$.
Then
\[
\D_k(G)=(k+1)n_1s+n_1-2+\lfloor n_1/2\rfloor=\D^*(G)+(k-1)\exp(G)+\lfloor n_1/2\rfloor .
\]
This holds for $n_1=2$, and, using Theorem~\ref{thmA}, for $n_1 \in \{3^b,2\cdot3^b\}$, $b \ge 1$; in
particular $\D_k(C_3\oplus C_{3s}\oplus C_{3s})=3s(k+1)+2$ for all $s \ge 1$ and $k \ge 2$. The
case $s=1$ is Theorem~\ref{thmC}(2), and the case $n_1=2$ is \cite[Theorem~3.4]{GS19}.
\end{theorem}
\begin{proof}
This is the argument of Girard and Schmid for $n_1=2$ \cite[Theorem~3.4]{GS19}, with
Theorem~\ref{thmA} in place of the value of $\D_k(C_2^3)$. Take $H=n_1G \cong C_s\oplus C_s$, so
$G/H \cong C_{n_1}^3$ and $\D_k(H)=(k+1)s-1 \ge 2$ for $s \ge 2$ \cite[Theorem~2.3]{GS19}, while
$\D_k(H)=k \ge 2$ for $s=1$. Lemma~\ref{transfer} gives $\D_k(G) \le n_1((k+1)s-1)+c(n_1)$, which
equals the bound of Lemma~\ref{lemL} as $n_1+\lfloor n_1/2\rfloor=3\lfloor n_1/2\rfloor+\delta(n_1)$.
\end{proof}

The case $n_1=2$ of Theorem~\ref{thmD} is \cite[Theorem~3.4]{GS19} (for $n=1$ there; Girard and
Schmid write the group as $C_2\oplus C_{2m}\oplus C_{2mn}$, so their $m$ is our $s$), and
Lemma~\ref{two} is \cite[Remark~5.3.3]{FS10}, written there as $\D_0(C_2^3)=3$ and
$k_{\D}(C_2^3)=2$ and credited to \cite{DOQ01}. Theorem~\ref{thmA} is needed for the cases
with $3 \mid n$ or $3 \mid n_1$: with the previously recorded value $\D_k(\G)=3k+6$ the same method
gives, for instance, only $\D_k(C_9^3) \le 9k+24$ and $\D_k(C_6^3) \le 6k+15$ for $k \ge 3$. As for
novelty: we have not found the values of Theorem~\ref{thmC}(2)--(3) for $b \ge 1$, of
Theorem~\ref{thmC}(3) for $n=2p^a$, or of Theorem~\ref{thmD} for $n_1 \ge 3$ in the sources we
searched, but we did not search MathSciNet or zbMATH and have not seen the printed text of
\cite{ZH26} (see Section~1 for its second arXiv version). The single value $\D_2(C_6^3)=25$ follows from printed facts alone
($\D_2(\G)=11$, $\D_k(C_2^3)=2k+3$ and \cite[Theorems~3.6 and~4.1]{FS10}), and we make no claim
for it. By \cite[Proposition~4.7.4]{CDG16}, Theorems~\ref{thmC} and~\ref{thmD} give the
corresponding generalized Noether numbers $\beta_k$ over algebraically closed fields of
characteristic not dividing $|G|$; for example $\beta_k(C_9^3)=9k+20$ for $k \ge 2$.

\section*{Acknowledgements}
AI tools were used to assist in preparing this work; the author takes full responsibility for its
content.


\begin{thebibliography}{99}
\bibitem{BHS09} G. Bhowmik, I. Halupczok and J.-C. Schlage-Puchta,
  Inductive methods and zero-sum free sequences, \emph{Integers} \textbf{9} (2009), A40, 515--536.
\bibitem{BSP07} G. Bhowmik and J.-C. Schlage-Puchta,
  Davenport's constant for groups of the form $\mathbb{Z}_3 \oplus \mathbb{Z}_3 \oplus
  \mathbb{Z}_{3d}$, in: \emph{Additive Combinatorics}, CRM Proc. Lecture Notes \textbf{43},
  ed. A. Granville, M. B. Nathanson and J. Solymosi, Amer. Math. Soc., 2007, 307--326;
  arXiv:math/0610416v1. Item numbers and quotations refer to the arXiv version; we have not seen
  the printed chapter.
\bibitem{BSP17} G. Bhowmik and J.-C. Schlage-Puchta,
  Davenport's constant for groups with large exponent, preprint, arXiv:1702.03403v1, 2017.
\bibitem{CDG16} K. Cziszter, M. Domokos and A. Geroldinger,
  The interplay of invariant theory with multiplicative ideal theory and with arithmetic
  combinatorics, in: \emph{Multiplicative Ideal Theory and Factorization Theory}, Springer,
  2016, 43--95.
\bibitem{DOQ01} C. Delorme, O. Ordaz and D. Quiroz,
  Some remarks on Davenport constant, \emph{Discrete Math.} \textbf{237} (2001), 119--128.
\bibitem{vEBK69} P. van Emde Boas and D. Kruyswijk,
  A combinatorial problem on finite abelian groups III, Report ZW 1969-008,
  Mathematisch Centrum, Amsterdam, 1969.
\bibitem{FGWZZ12} Y. Fan, W. Gao, G. Wang, Q. Zhong and J. Zhuang,
  On short zero-sum subsequences of zero-sum sequences,
  \emph{Electron. J. Combin.} \textbf{19}(3) (2012), \#P31.
\bibitem{FS10} M. Freeze and W. A. Schmid,
  Remarks on a generalization of the Davenport constant,
  \emph{Discrete Math.} \textbf{310} (2010), 3373--3389; arXiv:0905.4248. Item numbers and
  quotations refer to the arXiv version (versions~1 and~2 agree on them).
\bibitem{GS19} B. Girard and W. A. Schmid,
  Direct zero-sum problems for certain groups of rank three,
  \emph{J. Number Theory} \textbf{197} (2019), 297--316.
\bibitem{GG06} W. Gao and A. Geroldinger,
  Zero-sum problems in finite abelian groups: a survey,
  \emph{Expo. Math.} \textbf{24} (2006), 337--369.
\bibitem{GHK06} A. Geroldinger and F. Halter-Koch,
  \emph{Non-Unique Factorizations}, Chapman \& Hall/CRC, 2006.
\bibitem{HK92} F. Halter-Koch,
  A generalization of Davenport's constant and its arithmetical applications,
  \emph{Colloq. Math.} \textbf{63} (1992), 203--210.
\bibitem{MOSS15} L. E. Marchan, O. Ordaz, I. Santos and W. A. Schmid,
  Multi-wise and constrained fully weighted Davenport constants and interactions with coding
  theory, \emph{J. Combin. Theory Ser. A} \textbf{135} (2015), 237--267.
\bibitem{O69} J. E. Olson,
  A combinatorial problem on finite abelian groups I,
  \emph{J. Number Theory} \textbf{1} (1969), 8--10.
\bibitem{O69b} J. E. Olson,
  A combinatorial problem on finite abelian groups II,
  \emph{J. Number Theory} \textbf{1} (1969), 195--199.
\bibitem{Y26} S. C. Yiu,
  The fourth generalized Davenport constant of $C_5^3$, preprint, arXiv:2609.04950, 2026.
\bibitem{Z23} S. Zhang,
  On some zero-sum invariants for abelian groups of rank three,
  \emph{Publ. Math. Debrecen} \textbf{106} (2025), 225--240; arXiv:2310.05458.
\bibitem{Zh25} K. Zhao,
  On zero-sum subsequences in a finite abelian group of length not exceeding a given
  number, preprint, arXiv:2506.21383v1, 2025. Item numbers refer to version~1, except where
  version~2 (13 December 2026, with S. Hong), which carries the title of \cite{ZH26}, is named.
\bibitem{ZH26} K. Zhao and S. Hong,
  On zero-sum subsequences over finite abelian groups of length not exceeding a given number,
  \emph{Colloq. Math.} \textbf{181} (2026), 85--115.
\end{thebibliography}
\end{document}